\documentclass[11pt]{article}

\usepackage[T1]{fontenc}
\usepackage[british]{babel}
\usepackage{newtxtext,newtxmath}
\usepackage[a4paper,textwidth=165mm,top=21mm,bottom=22mm]{geometry}
\usepackage{graphicx,booktabs,longtable,flafter,placeins,float}
\usepackage[font=small,labelfont=bf]{caption}
\usepackage[numbers,sort&compress]{natbib}
\usepackage{xcolor}
\usepackage{microtype}
\usepackage{xurl}
\definecolor{linkblue}{HTML}{164B77}
\usepackage[colorlinks,allcolors=linkblue]{hyperref}
\hypersetup{pdftitle={The Manchester Inhomogeneous Radiation Chemistry by Linear Expansions (MIRaCLE) Toolkit: From Homogeneous Water Radiolysis to Processes Involving Immersed Surfaces},pdfauthor={Fred J. Currell and Marcus Webb}}
\DeclareRobustCommand{\HtwoO}{\ensuremath{\mathrm{H_2O}}}
\DeclareRobustCommand{\Otwo}{\ensuremath{\mathrm{O_2}}}
\DeclareRobustCommand{\Hp}{\ensuremath{\mathrm{H}^{+}}}
\DeclareRobustCommand{\OHd}{\ensuremath{{}^{\bullet}\mathrm{OH}}}
\DeclareRobustCommand{\Hd}{\ensuremath{\mathrm{H}^{\bullet}}}
\DeclareRobustCommand{\eaq}{\ensuremath{e^{-}_{\mathrm{aq}}}}
\DeclareRobustCommand{\HtwoOtwo}{\ensuremath{\mathrm{H_2O_2}}}
\DeclareRobustCommand{\Htwo}{\ensuremath{\mathrm{H_2}}}

\DeclareRobustCommand{\OHm}{\ensuremath{\mathrm{OH}^{-}}}
\DeclareRobustCommand{\Odm}{\ensuremath{\mathrm{O}^{\bullet-}}}
\DeclareRobustCommand{\HOtwod}{\ensuremath{\mathrm{HO_2}^{\bullet}}}

\DeclareRobustCommand{\Otwodm}{\ensuremath{\mathrm{O_2}^{\bullet-}}}
\DeclareRobustCommand{\Othreedm}{\ensuremath{\mathrm{O_3}^{\bullet-}}}

\DeclareRobustCommand{\NtwoO}{\ensuremath{\mathrm{N_2O}}}
\DeclareRobustCommand{\Ntwo}{\ensuremath{\mathrm{N_2}}}

\newcommand{\SupplementaryCitations}{\citep{ElliotBartels2009,Anbar1973,PlummerBusenberg1982,Wang2010,Horne2020Data,Horne2020Formate,Myers2025SolvatedO,Sehested1983Ozone,Fewell2019,Nafradi2020VUV,Quici2008VUV,ASTAR_NIST,Kreipl2009,CollinsKimball1949,HirokiLaVerne2005,Ishihara1995Deaerator,MerckWaterGrades}.}

\newcommand*{\VideoRecordURL}{https://doi.org/10.5281/zenodo.24941238}

\newcommand{\VideoRecordNote}{%
  \ifx\VideoRecordURL\empty
    Videos S1--S5 are listed in the supplementary information.%
  \else
    Videos S1--S5 are available from the \href{\VideoRecordURL}{supplementary video record}.%
  \fi}
\title{The Manchester Inhomogeneous Radiation Chemistry by Linear Expansions (MIRaCLE) Toolkit: From Homogeneous Water Radiolysis to Processes Involving Immersed Surfaces}
\author{Fred J. Currell\textsuperscript{1,2,*}%
  \enspace\href{https://orcid.org/0000-0001-9280-4724}{\textsc{orcid}}
  \and Marcus Webb\textsuperscript{3}%
  \enspace\href{https://orcid.org/0000-0002-9440-5361}{\textsc{orcid}}}
\date{}
\begin{document}
\maketitle
\begin{center}
\small
\textsuperscript{1}Department of Chemistry, The University of Manchester, Manchester M13 9PL, UK\\
\textsuperscript{2}Dalton Cumbrian Facility, The University of Manchester, Cumbria CA24 3HA, UK\\
\textsuperscript{3}Department of Mathematics, The University of Manchester, Manchester M13 9PL, UK\\
\textsuperscript{*}Correspondence: \href{mailto:frederick.currell@manchester.ac.uk}{frederick.currell@manchester.ac.uk}
\end{center}
\begin{abstract}
Here we show, using the Manchester Inhomogeneous Radiation Chemistry by Linear Expansions (MIRaCLE) toolkit, how thin-layer water experiments could diagnose chemical processes at immersed surfaces undergoing radiolysis. Stable bulk hydrogen and peroxide inventories retain a memory of fast interfacial chemistry. Matched electron and VUV calculations reveal source-dependent product responses, with illustrative oxygen and organic-impurity comparisons confirming their persistence under the conditions examined. Implementation of homogeneous and spatially inhomogeneous calculations, symmetry, boundary conditions and time-dependent sources is illustrated. Thin-layer simulations then compare four hypothetical hydrogen-surface mechanisms over 0.1 s. With synthetic observations and an illustrative error model, the analysis demonstrates the feasibility of the proposed experiments and the importance of multichannel measurements: joint hydrogen and peroxide readings under electron and VUV irradiation constrain different combinations of surface processes. This analysis demonstrates a ready route for MIRaCLE to support safety-case work by propagating joint laboratory constraints into carefully bounded plant-scale predictions.
\end{abstract}
\medskip

\section{Introduction}
\subsection{Scientific Motivation}

Ionising radiation in water produces a population of reactive species, including solvated electrons, hydroxyl radicals and hydrogen atoms. Their subsequent reactions form products such as molecular hydrogen and hydrogen peroxide. Both the reactive species and their products undergo diffusion. Modelling this reaction--diffusion chemistry can help interpret measurements and design experiments across radiation chemistry, materials science and biology \citep{Kreipl2009,RamosMendez2018,SpotheimMaurizot2008}.

In medicine, water radiolysis contributes to the chemical pathways connecting energy deposition to biomolecular damage, including radical-induced DNA lesions \citep{vonSonntag2006}. It is therefore important to radiotherapy, including FLASH irradiation, where the temporal delivery of dose can alter radical concentrations and competing reaction pathways \citep{Wardman2020}. In nuclear technology, predicting radiolytic products informs coolant-chemistry control and corrosion assessment in water-cooled fission and fusion systems \citep{Macdonald2022,ElliotBartels2009}. Related processes influence hydrogen generation, interfacial redox chemistry and the behaviour of materials in radioactive-waste environments \citep{Das2013}.

The oxidising and reducing species generated in water also provide routes to pollutant destruction in environmental remediation and wastewater treatment \citep{Getoff1996,WojnarovitsTakacs2016}, and contribute to the chemistry underlying food irradiation and radiation sterilisation \citep{WoodsPikaev1994}. Water is also a reference medium for medical dosimetry and the determination of beam-quality corrections \citep{Medin2006}. At much smaller length scales, accounting for radiolysis is essential to interpreting \textit{in situ} liquid-phase electron microscopy, where the imaging beam can change the solution chemistry and the processes being observed \citep{Fritsch2025}.

Water radiation chemistry also has a role in space and planetary environments, including the formation and survival of prebiotic molecules \citep{Draganic1993}. In water-rich interstellar ice mantles, energetic radiation produces low-energy secondary electrons that can open chemical pathways complementary to those driven by non-ionising photons \citep{Arumainayagam2019,Wu2024}. Extending liquid-water models to these environments requires transport and reaction descriptions appropriate to the temperature and solid phase: molecular mobility in amorphous ice differs strongly from that in liquid water \citep{Ghesquiere2015}. Effective reaction-rate models fitted to irradiated-ice experiments provide one route to describing this chemistry \citep{MoraesPilling2026}.

Track-structure Monte Carlo methods describe the stochastic sequence of radiation interactions and can follow the diffusion and reactions of the resulting chemical species. The PARTRAC framework connects physical track structure, physicochemical processes and chemical evolution to models of radiation-induced DNA damage \citep{Friedland2011}. Within PARTRAC, \citet{Kreipl2009} calculated time-dependent water-radiolysis yields for photon, electron and ion irradiation, examining how radiation quality and track structure influence subsequent chemistry. Other implementations include the simulation of radiolysis and subsequent chemistry in TOPAS-nBio \citep{RamosMendez2018} and the independent reaction times method in Geant4-DNA, which samples reaction times to improve the computational efficiency of the chemical stage \citep{RamosMendez2020}.

Continuum reaction--diffusion models evolve concentration distributions including the effects of reaction, diffusion and spatially or temporally varying sources. Dissolved oxygen and scavenger concentrations can be varied directly, avoiding explicit sampling of discrete solute molecules. Continuous source terms also permit efficient comparisons of dose rate and temporal delivery.

A smooth concentration description must nevertheless represent the relevant spatial correlations. Perkins et al. showed that stochastic initialisation can enable rapid continuum prediction of subsequent radiolytic yields, sometimes from a single converged simulation \citep{PerkinsInPress}. Their calculations use the Manchester Inhomogeneous Radiation Chemistry by Linear Expansions (MIRaCLE) toolkit, whose spectral framework and applications were described by Bradshaw et al. \citep{Bradshaw2023}. Further development of this stochastic--continuum bridge, including avoidance of the self-interactions identified by Perkins et al., is anticipated.

Here we introduce MIRaCLE through a teaching example, continuous homogeneous irradiation and spatially inhomogeneous applications. MIRaCLE is currently provided as software-as-a-service through a server, with access initially limited to collaborators. Users can begin simulations once given credentials, without us exporting a potentially sensitive codebase. Wider distribution is planned as the documentation and examples mature.

\subsection{Mathematical Framework and Numerical Methods}
Following Bradshaw et al. \citep{Bradshaw2023}, the concentration vector $\boldsymbol\rho(\mathbf{x},t)$ obeys
\begin{equation}
 \frac{\partial\boldsymbol\rho}{\partial t}
 =\mathbf D\nabla^2\boldsymbol\rho+\mathbf R(\boldsymbol\rho)+\mathbf s(\mathbf x,t),
 \label{eq:paper-reaction-diffusion}
\end{equation}
where species $i$ has diffusion term $D_i\nabla^2\rho_i$, $\mathbf R$ describes chemical reactions and $\mathbf s$ is the irradiation source. Each calculation uses a fixed temperature to determine diffusion coefficients and reaction rates.

\begin{figure}[!htbp]
\centering
\resizebox{.95\linewidth}{!}{%
  \includegraphics[trim=16bp 0bp 449.24bp 0bp,clip]{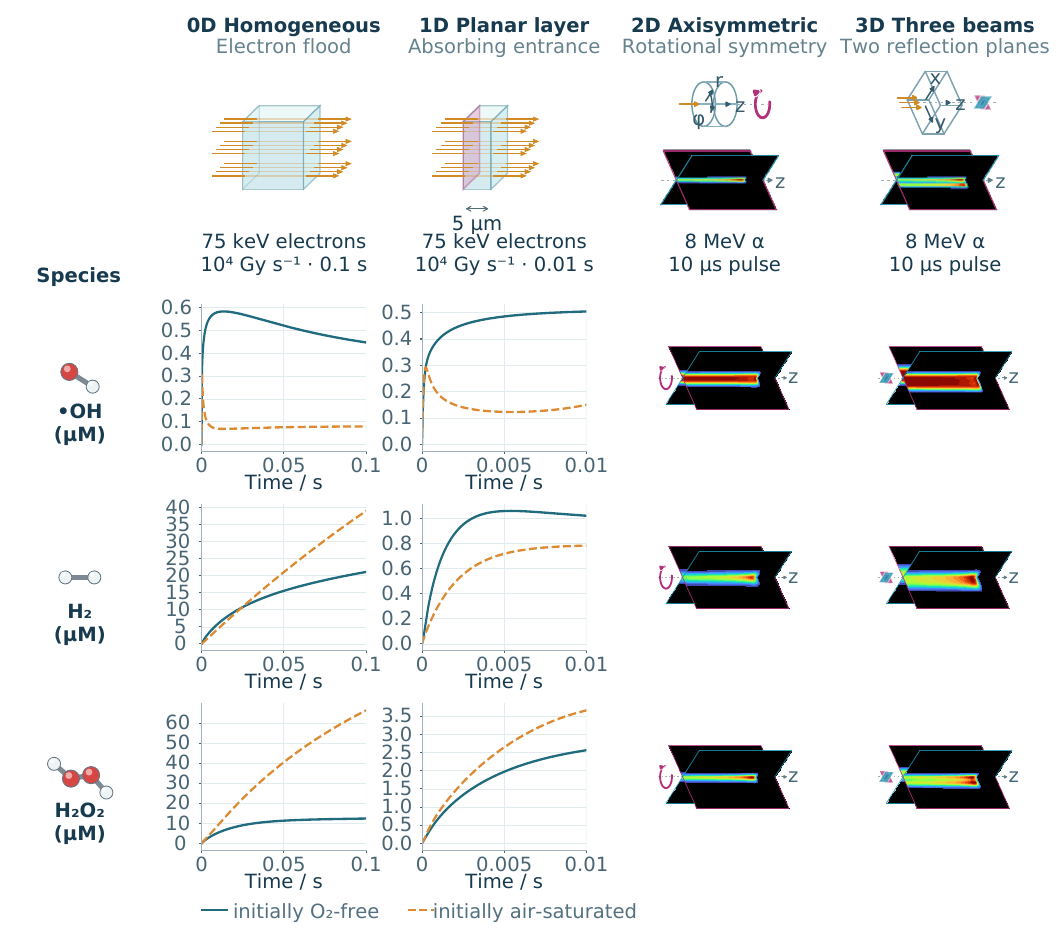}%
  \includegraphics[trim=72bp 0bp 5bp 0bp,clip]{figures/Figure_1_text.pdf}}
\caption{Examples of homogeneous (0D), planar (1D), axisymmetric (2D) and Cartesian (3D) MIRaCLE simulations. The upper row shows geometries and source distributions; the lower rows show \OHd{}, \Htwo{} and \HtwoOtwo{}. The 0D and 1D examples compare zero and 258\,$\mu$M initial \Otwo{} (solid teal and dashed orange), without replenishment, under 75-keV electrons at $10^4$\,Gy\,s$^{-1}$; the 1D layer is 5\,$\mu$m thick with the boundaries described in Section~\ref{sec:dimensional-showcase}. Alpha fields are shown at 100\,$\mu$s after onset of a 10-$\mu$s pulse, using the inputs described in Supplementary Section~\ref*{SI-sec:alpha-source}; their full $x=0$ and $y=0$ sections extend $\pm12\,\mu$m transversely and 0--100\,$\mu$m in depth. Supplementary Videos~S1 and S2 extend these simulations to 1\,ms and include \eaq{}.}
\label{fig:dimensional-showcase}
\end{figure}

In a homogeneous (0D) model the diffusion term vanishes. MIRaCLE can also solve one-, two- and three-coordinate spatial problems, using geometries and boundary conditions appropriate to the physical system. For examples, see Figure~\ref{fig:dimensional-showcase}. The spatial fields are represented by linear expansions in basis functions chosen for the domain and boundary conditions. For a scalar field this can be written $\rho(\mathbf{x},t)=\sum_{n=0}^{N}c_n(t)\phi_n(\mathbf{x})$. For a multidimensional domain formed by combining simpler domains, the basis functions are products of functions for the individual coordinates. For example, in two Cartesian dimensions a basis function can be written $\phi_{nm}(x,y)=\phi_n(x)\psi_m(y)$. Diffusion is propagated in the basis representation; reaction updates are evaluated in physical space. The numerical framework uses splitting and a linearly implicit reaction update, with options for adaptive temporal and spatial resolution \citep{Bradshaw2023}.

\begin{figure}[!htbp]
\centering
\includegraphics[width=\linewidth,height=.75\textheight,keepaspectratio]{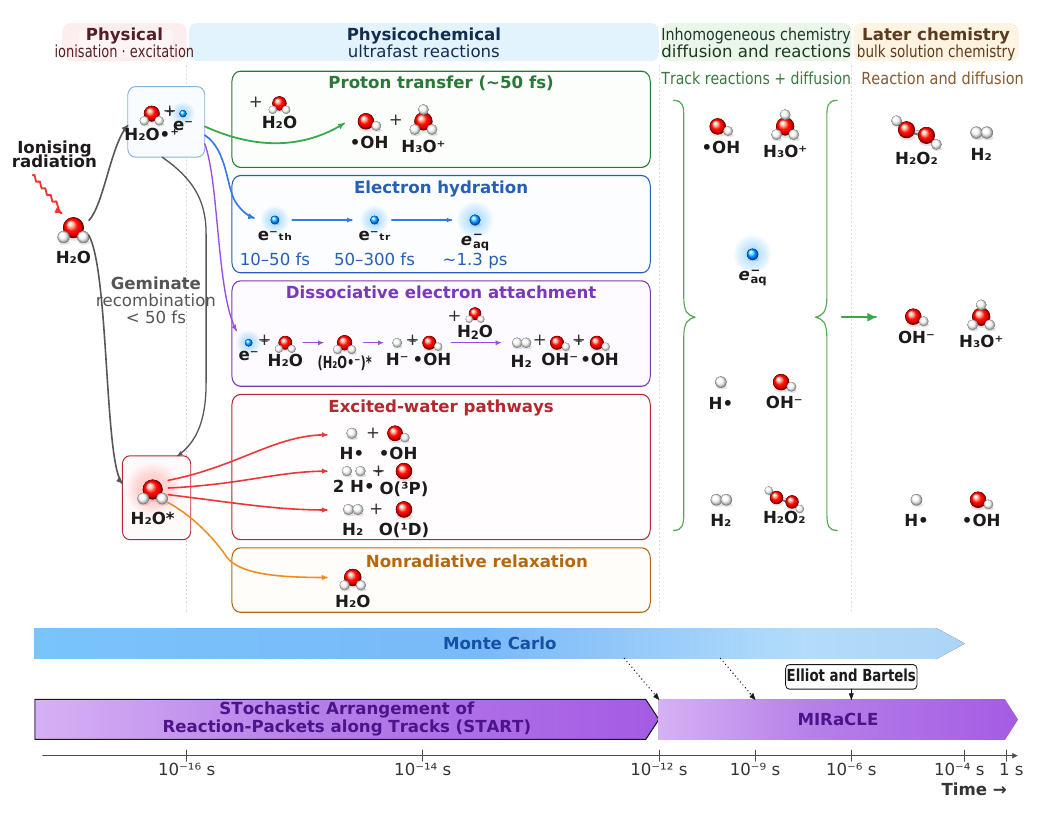}
\caption{Stages of water radiolysis and chemical inputs to MIRaCLE, drawing on Jay-Gerin \citep{JayGerin2025}. START denotes the STochastic Arrangement of Reaction-packets along Tracks described by Perkins et al. \citep{PerkinsInPress}. Dotted diagonal arrows illustrate Monte Carlo handovers at $10^{-12}$ and $10^{-9}$\,s; suitable initial conditions permit other times, and this interface remains under development. The Elliot--Bartels input at $10^{-6}$\,s supplies effective yields for initial concentrations or irradiation source terms \citep{ElliotBartels2009}.}
\label{fig:radiolysis-timeline}
\end{figure}

Figure~\ref{fig:radiolysis-timeline} shows some routes for supplying chemical initial conditions to MIRaCLE. Continuum handover requires suitable initial conditions and should not precede approximately 1\,ps, when electron solvation is complete or nearly complete. Perkins et al. demonstrate stochastic initialisation near this time \citep{PerkinsInPress}; the effective 1-$\mu$s yields used below omit these ultrafast pathways.

\subsection{MIRaCLE Features}

The toolkit provides
\begin{itemize}\setlength{\itemsep}{2pt}\setlength{\parsep}{0pt}
\item Jupyter notebook interfaces that let users focus on chemistry and physics without programming the numerical methods.
\item Geometries and symmetry reductions for compact spatial representations.
\item User-defined species and reactions for any fluid with known chemistry.
\item Direct variation of low scavenger and impurity concentrations.
\item Spatially and temporally varying sources, including pulses, and animated concentration fields.
\item Reflecting, absorbing and other boundary conditions.
\item Adaptive temporal and spatial resolution.
\end{itemize}

Undergraduate and postgraduate students and researchers in chemistry, physics, mathematics, engineering and nuclear technology have developed useful simulations within a few hours of starting to use the toolkit.

\subsection{Interfacial chemistry recorded in molecular products}

Short-lived chemical events can have consequences that persist in longer-lived products. Interfaces can also affect those yields. For water adsorbed on oxides, \citet{Petrik2001Interfacial} found oxide-dependent hydrogen yields and proposed interfacial energy transfer as a mechanism for enhancement on some materials. In irradiated iron-oxide--water slurries, \citet{ReiffLaVerne2015} observed hydrogen yields that depended on oxide type and water fraction. These studies establish important precedents for surface-dependent product yields, although their geometries and mechanisms differ from the immersed thin-layer models considered here.

Much previous work emphasises solid-to-liquid energy transfer \citep{McMahon2011Nanoparticles,Villagomez2019Clusters,Villagomez2021Equivalence,LaVerneTandon2002,LaVerne2005Zirconia}, including proposed exciton transfer \citep{Petrik2001Interfacial}. Surface reactions with radiolytic products have received less attention; one example is the interfacial mechanism discussed by \citet{SicardRoselli2014}.

Both energy transfer and surface chemistry are needed for a complete description. Standard Monte Carlo chemical-kinetics tools, including PARTRAC and Geant4-DNA \citep{Friedland2011,RamosMendez2020}, do not readily admit general reactive-surface models. MIRaCLE permits their exploration; combining approaches such as those of \citet{McMahon2011Nanoparticles} and \citet{PerkinsInPress} could also address energy transfer within MIRaCLE.

By affecting reactions that form or consume stable products, an immersed surface may leave a longer-lived signature in bulk hydrogen and peroxide inventories. We test this possibility with four hydrogen-surface models under electron and VUV irradiation, following the coupled water chemistry.

\section{Materials and Methods}
\subsection{Model Components and Basic Commands}
MIRaCLE uses nanometres, nanoseconds and molar concentration. A calculation begins with a \texttt{World} specifying geometry and medium, usually water. The \texttt{addspecies!} command registers species, diffusion coefficients (nm$^2$\,ns$^{-1}$) and initial concentrations, either homogeneous or spatial profiles with units of M; the default concentration is 0\,M.

The \texttt{addreaction!} command defines a reaction and its rate coefficient. A second-order rate coefficient is in M$^{-1}$\,ns$^{-1}$. A first-order rate coefficient is in ns$^{-1}$. For $2\mathrm A\to\mathrm B$ with event rate $k\rho_{\mathrm A}^{2}$, the reaction contributes $-2k\rho_{\mathrm A}^{2}$ to the reaction term for A and $+k\rho_{\mathrm A}^{2}$ to that for B. The event coefficient and the coefficient for disappearance of A must therefore be distinguished when translating literature values.

\texttt{simulate} evolves the system over a specified interval in ns. Outputs include concentration histories, profiles and spatial integrals. Boundary conditions default to reflecting Neumann conditions; sources, boundaries and numerical settings can be changed. Furthermore, concentration histories can be interpolated at any point in space and time.

\subsection{A Toy Radiolysis Example}
\begin{figure}[!htbp]
\centering
\includegraphics[width=\linewidth]{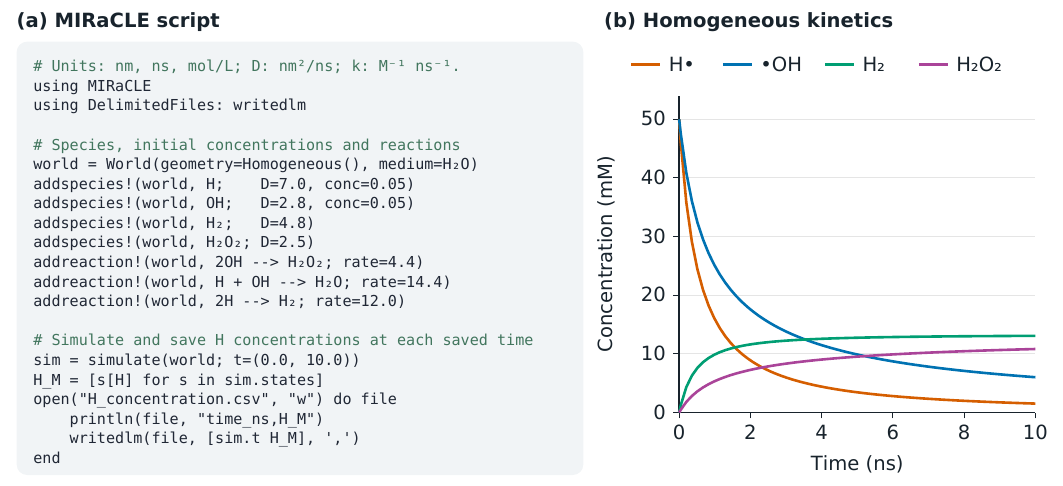}
\caption{Homogeneous radiolysis example. (a) Explicit species and reaction definitions. (b) Calculated concentrations over the first 10\,ns. The four \texttt{addspecies!} and three \texttt{addreaction!} calls in (a) can be replaced by \texttt{add\_chemistry\_list!(world, "ToyRadiolysis")}, followed by two \texttt{addspecies!} calls to set the initial concentrations of \Hd{} and \OHd{} to 50\,mM each.}
\label{fig:paper-toy}
\end{figure}

Figure~\ref{fig:paper-toy} shows the Julia code and concentration histories for a homogeneous model with three reactions
\begin{align}
 2\OHd{} &\longrightarrow \HtwoOtwo{},\\
 \Hd{}+\OHd{} &\longrightarrow \HtwoO{},\\
 2\Hd{} &\longrightarrow \Htwo{}.
\end{align}

The rate coefficients are $4.4$, $14.4$ and $12.0$\,M$^{-1}$\,ns$^{-1}$, respectively. Both radicals are initially present at a concentration of 50\,mM and all other tracked species start at zero concentration. There is no irradiation. Water is the implicit solvent, so its formation is not tracked. Hence the tracked species alone do not conserve H or O atoms. Default adaptive time stepping is used.

\subsection{Chemistry Lists}
\begin{figure}[!htb]
\centering
\includegraphics[width=.91\linewidth]{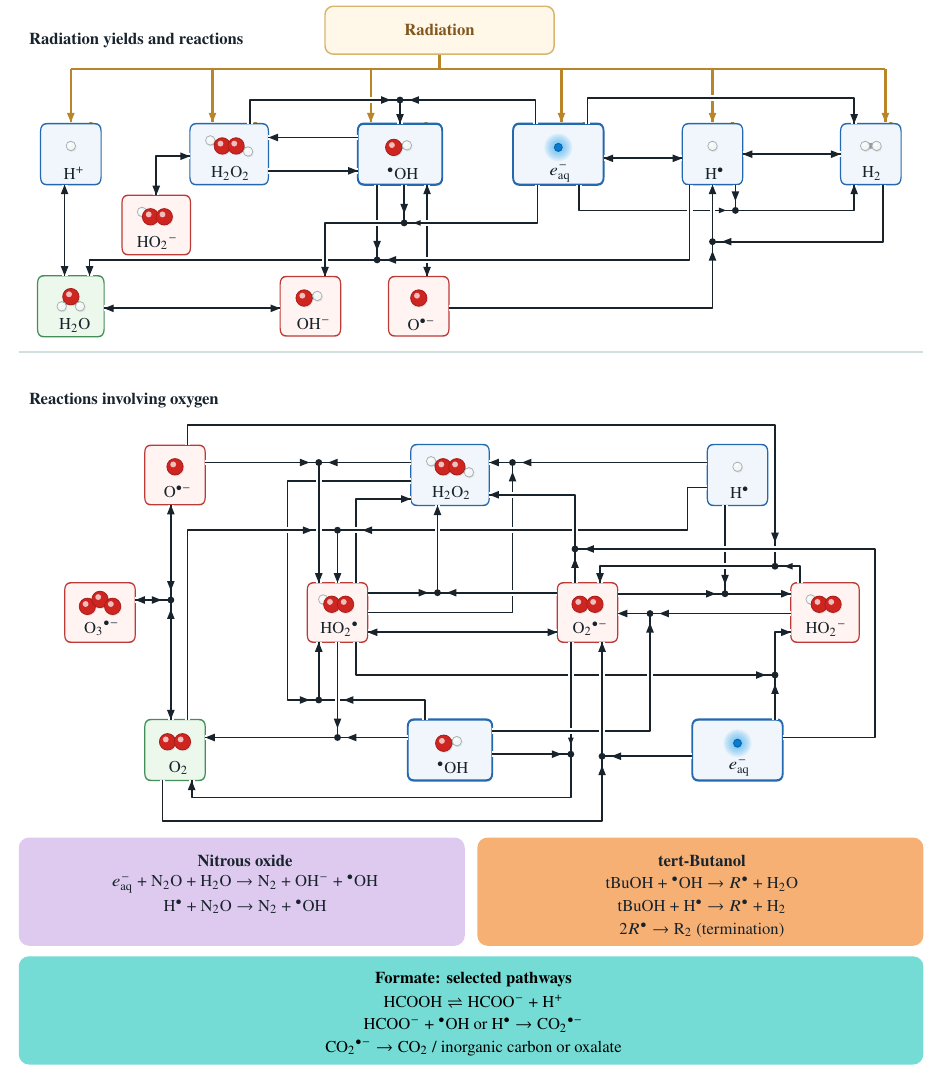}
\caption{EBmod reference-core network and selected extensions. Arrows point from reactants into black reaction junctions and towards product boxes. The upper network shows the core reactions outside the oxygen set and the source yields (gold arrows). The lower network shows reactions involving \Otwo{}, \HOtwod{}, \Otwodm{} or \Othreedm{}. The shaded panels show selected nitrous oxide, tert-butanol and formate pathways. $R^\bullet$ is the tert-butanol radical. Its termination is simplified and some formate reactants and coproducts are omitted. Supplementary Section~\ref*{SI-sec:chemistry} lists the reactions and their stoichiometry.}
\label{fig:ebmod-network}
\end{figure}

Chemistry lists group reactions for reuse and offer known, validated heterogeneous chemistry collections. The list \texttt{ElliotBartels09} implements the Elliot--Bartels rates \citep{ElliotBartels2009}; some further adaptations to this reference core are documented in Supplementary Section~\ref*{SI-sec:chemistry}. \texttt{EBmod} combines the core with selectable scavenger extensions, listed in Tables~\ref*{SI-tab:core} and~\ref*{SI-tab:extensions}. Figure~\ref{fig:ebmod-network} summarises the network. Its source arrows represent the approximately 1-$\mu$s escape yields recommended by Elliot and Bartels \citep{ElliotBartels2009}, after early track chemistry, rather than direct formation in the initial interaction. Radical recombination can contribute to the molecular yields; prompt pathways can also form \Htwo{} \citep{JayGerin2025}. The selected scavenger subsets and their assumptions are documented in Supplementary Sections~\ref*{SI-sec:chemistry} and~\ref*{SI-sec:surface-impurities}.

\subsection{Dimensionality, Symmetry and Time-Dependent Output}\label{sec:dimensional-showcase}
The representations in Figure~\ref{fig:dimensional-showcase} use different sources and observation times to illustrate MIRaCLE's modelling capabilities. In the 0D model, no spatial coordinate is involved: only the chemical concentrations change with time. The 1D column represents a laterally uniform water layer. Concentrations vary with distance normal to its faces, while translational symmetry removes the two lateral coordinates. Its irradiated face absorbs every mobile species and the opposite face reflects them; the plotted concentrations are spatial averages. This absorbing boundary is distinct from the illustrative surface-reaction layers introduced later.

For the single circular microbeam, rotational symmetry removes dependence on the azimuthal angle $\phi$. The native cylindrical calculation retains radius $r$ and depth $z$, allowing both radial diffusion and axial source variation. The 2D designation therefore refers to two independent coordinates within a three-dimensional physical cylinder. Three parallel microbeams break this rotational symmetry and require a Cartesian field $\rho_i(x,y,z,t)$. Their symmetric arrangement, initial solution and outer boundaries permit reflection at $x=0$ and $y=0$, so only one quadrant needs to be simulated. Use of reflection symmetry in this way reduces the domain size while retaining three independent spatial coordinates. The small mirror-plane symbols and the full colour sections in Figure~\ref{fig:dimensional-showcase} use these same planes and the same projected $z$-axis. The alpha sources switch off after a 10-$\mu$s pulse while reaction--diffusion continues; animations of these simulations are shown in Videos~S1 and S2.

\subsection{Irradiation Sources and Yields}\label{sec:irradiation-sources}
The command \texttt{addsource!(world, species, source)} specifies a zeroth-order irradiation source with optional spatial and temporal dependence. If $G_i$ is the yield per 100\,eV absorbed and $\dot d$ the local dose rate in Gy\,s$^{-1}$, its molar source rate is
\begin{equation}
 s_i=\frac{\rho_m\dot d\,G_i}{100\,E_{\rm eV}N_{\rm A}},
 \label{eq:paper-dose-source}
\end{equation}
where $\rho_m$ is the medium mass density in kg\,L$^{-1}$, $E_{\rm eV}$ is one electronvolt in joules, and $N_{\rm A}$ is Avogadro's constant. The result is in mol\,L$^{-1}$\,s$^{-1}$; dividing by $10^9$ converts it to MIRaCLE base units of M\,ns$^{-1}$. The X-ray and electron yields are given in Section~\ref*{SI-sec:ionising-source-yields} of the Supplementary Materials.

X-rays and electrons use the approximately 1-$\mu$s low-LET Elliot--Bartels escape yields as effective continuous sources \citep{ElliotBartels2009}. For nominal 172\,nm VUV irradiation we assume, at a nominal chemical age of 1\,ps, $(G_{\eaq},G_{\OHd},G_{\Hd},G_{\Hp},G_{\Htwo{}},G_{\HtwoOtwo{}})=(0.624,5.827,5.202,0.624,0,0)$. Heit et al. inferred an OH yield of $0.42\pm0.04$ per photon by methanol scavenging and actinometry \citep{Heit1998,Kuhn2004}. We interpret 0.42 as total OH, adopt an electron yield of 0.045 per photon \citep{Nafradi2020VUV}, and assign the remaining 0.375 to H and OH; zero molecular inputs are placeholders. Conversion, branching assumptions and absorption are detailed in Supplementary Section~\ref*{SI-sec:vuv-source}.

\FloatBarrier
\section{Results}
\subsection{Homogeneous chemistry under continuous irradiation}
\label{sec:homogeneous-dose-results}

\begin{figure}[!htbp]
\centering
\leavevmode\vbox{\offinterlineskip
  \hbox{\includegraphics[scale=0.80,trim=20bp 284bp 9bp 0bp,clip]{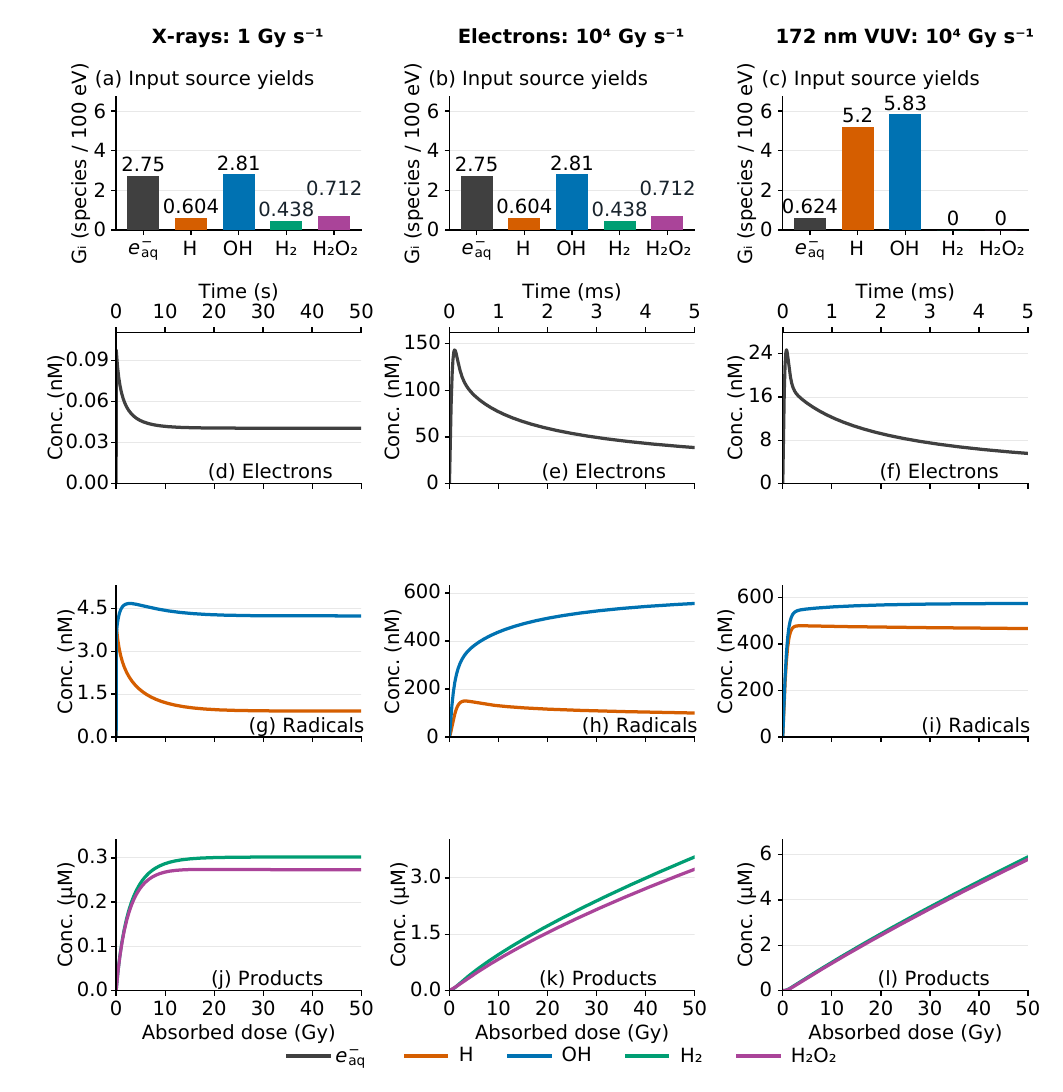}}%
  \hbox{\includegraphics[scale=0.80,trim=20bp 162bp 9bp 273bp,clip]{figures/Figure_5_text.pdf}}%
  \hbox{\includegraphics[scale=0.80,trim=20bp 0bp 9bp 396bp,clip]{figures/Figure_5_text.pdf}}}
\caption{Homogeneous irradiation by X-rays at 1\,Gy\,s$^{-1}$, electrons and 172\,nm VUV at $10^4$\,Gy\,s$^{-1}$. Source yields (a--c), in species per 100\,eV absorbed by water, share colours with the concentration curves: \eaq{} (d--f), \Hd{}/\OHd{} (g--i) and molecular products (j--l). Upper time axes apply to all concentration rows in a column. The \Htwo{} and \HtwoOtwo{} curves are nearly coincident in panel (l).}
\label{fig:homogeneous-sources-dose}
\end{figure}

Unless stated otherwise, the simulations below use the EBmod reference-core chemistry at 25\,$^\circ$C, initial pH~7 and zero initial dissolved \Otwo{}. Oxygen may subsequently form and react.\label{sec:reference-conditions} Figure~\ref{fig:homogeneous-sources-dose} shows results obtained using this full network. The \Hp{} source strength equals that of \eaq{} and is omitted from the yield bars. The common 0--50\,Gy interval corresponds to 50\,s for X-rays at 1\,Gy\,s$^{-1}$ and 5\,ms for electrons and VUV at $10^4$\,Gy\,s$^{-1}$. Since X-rays and electrons have the same effective yields, their differences are due to macroscopic dose-rate effects: the X-ray molecular products approach a plateau while the electron products are still accumulating. Table~\ref{tab:homogeneous-source-comparison} gives the concentrations in each case after 50\,Gy of dose deposition. The similar \Htwo{}-to-\HtwoOtwo{} ratios for electrons and VUV arise despite different radical source yields. The VUV source gives predominantly radical production with a small electron/ion branch (Section~\ref{sec:irradiation-sources}).

\begin{table}[!htbp]\centering
\caption{Concentrations at 50\,Gy for Figure~\ref{fig:homogeneous-sources-dose}.}\label{tab:homogeneous-source-comparison}
\small\begin{tabular}{lrrr}\toprule Species & X-rays & Electrons & VUV \\ \midrule
\Htwo{} ($\mu$M) & 0.302 & 3.56 & 5.89 \\
\HtwoOtwo{} ($\mu$M) & 0.273 & 3.23 & 5.78 \\
\Hd{} (nM) & 0.910 & 100 & 467 \\
\OHd{} (nM) & 4.23 & 557 & 575 \\
\eaq{} (nM) & 0.0406 & 38.6 & 5.58 \\ \bottomrule\end{tabular}\end{table}

\subsection{Radiolysis in Thin Water Layers}
\label{sec:slab-bridge}

The main purpose of the rest of this section is to illustrate the inclusion of interfacial processes in the current version of MIRaCLE and thereby demonstrate the feasibility of a new generation of thin-water-layer experiments to probe radiolytic effects involving immersed surfaces. The signatures of these processes can be inferred from the stable molecular products, which would be mixed during transport from the thin layer to a region for analysis. Hence the emphasis is on average product concentrations at fixed times. Although the surfaces considered are generic and therefore fictitious, they serve as examples for testing the feasibility of probing radiolytic processes at immersed surfaces.

\begin{figure}[!htbp]
\centering
\leavevmode\vbox{\offinterlineskip
  \hbox{\includegraphics[scale=0.80,trim=10bp 323bp 10bp 0bp,clip]{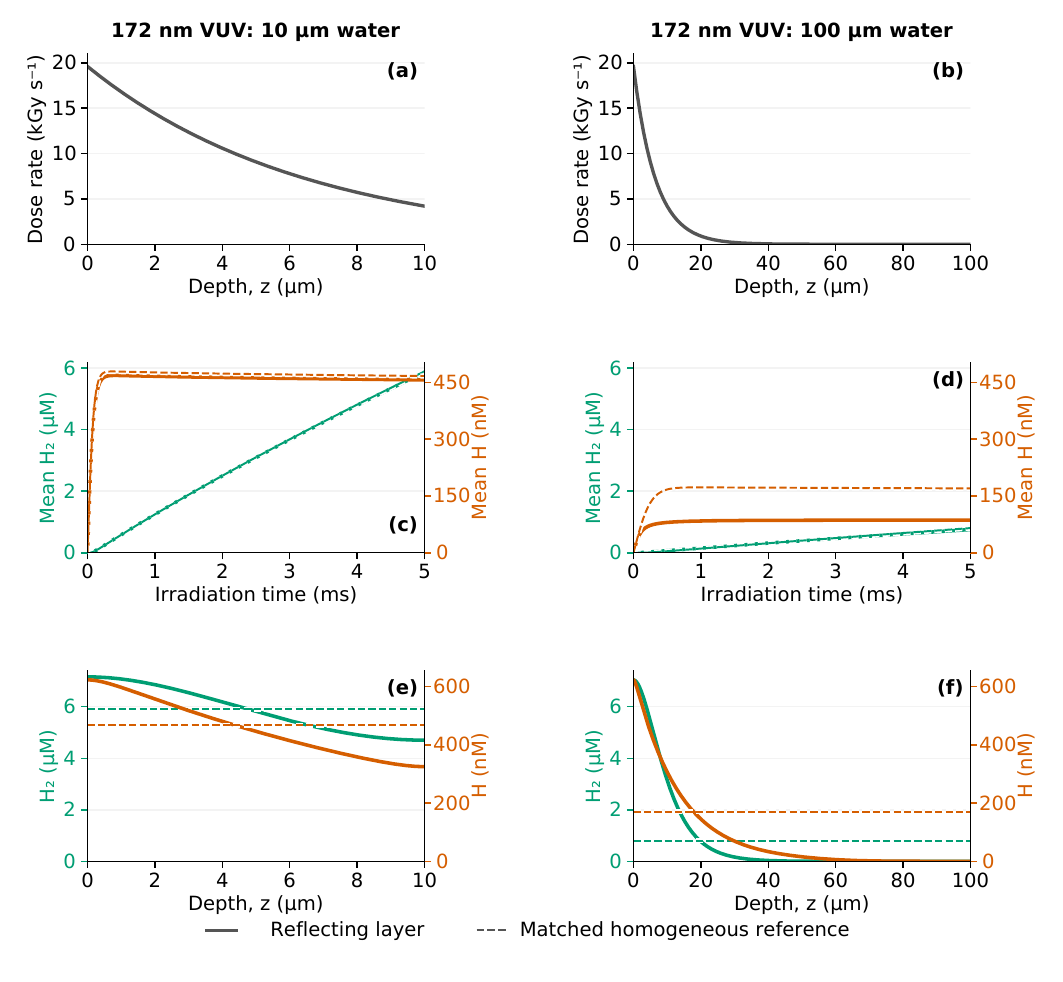}}%
  \hbox{\includegraphics[scale=0.80,trim=10bp 175bp 10bp 164bp,clip]{figures/Figure_6_text.pdf}}%
  \hbox{\includegraphics[scale=0.80,trim=10bp 0bp 10bp 314bp,clip]{figures/Figure_6_text.pdf}}}
\caption{VUV irradiation calculations for 10\,$\mu$m (left) and 100\,$\mu$m (right): (a,b) local dose rate; (c,d) mean concentrations; (e,f) profiles at 5\,ms. \Htwo{} (green, left axis) and \Hd{} (orange, right axis) are shown as solid lines for the layers and dashed lines for matched homogeneous calculations.}
\label{fig:slab-bridge}
\end{figure}

Keeping otherwise the same conditions as in Section~\ref{sec:homogeneous-dose-results}, we next model irradiation of 10- and 100-$\mu$m layers with a laterally uniform, attenuated VUV beam and reflecting faces. The common incident intensity gives an entrance dose rate of 19.6\,kGy\,s$^{-1}$ and depth-averaged rates of 10.0 and 1.27\,kGy\,s$^{-1}$, respectively: 50 and 6.36\,Gy after 5\,ms. Figure~\ref{fig:slab-bridge} compares the spatial results with homogeneous calculations matched to each mean rate.

\Hd{} and \Htwo{} develop depth gradients due to intensity attenuation through the sample, despite the reflecting boundaries. Table~\ref{tab:slab-means} compares the average concentrations with the corresponding homogeneous results at 5 ms. The thicker layer shows a larger difference between the spatially resolved and matched homogeneous \Hd{} concentrations under these conditions. The inhomogeneous source concentrates production near the irradiated face, giving enhanced local concentrations for the mobile chemical species. However, enhanced rates of competing reactions, such as $\Hd{}+\OHd{}\to\HtwoO{}$, mean that the average \Htwo{} concentrations are slightly lower than the matched homogeneous values. This result illustrates the importance of properly considering source inhomogeneity.
\begin{table}[!htbp]\centering\caption{Mean concentrations after 5 ms in the VUV-irradiated layers with reflecting boundary conditions for all mobile species, and in the corresponding homogeneous calculations.}\label{tab:slab-means}
\small\begin{tabular}{lrrrr}\toprule Layer & \multicolumn{2}{c}{\Hd{} (nM)} & \multicolumn{2}{c}{\Htwo{} ($\mu$M)} \\ & Layer & Homogeneous & Layer & Homogeneous \\ \midrule
10 $\mu$m & 456 & 467 & 5.87 & 5.89 \\ 100 $\mu$m & 86.0 & 170 & 0.756 & 0.803 \\ \bottomrule\end{tabular}\end{table}

\subsection{An Absorbing Boundary and Layer Thickness Dependence}
\label{sec:mixed-boundary}
\begin{figure}[!htbp]
\centering
\includegraphics[scale=0.80,trim=10bp 10bp 10bp 4bp,clip]{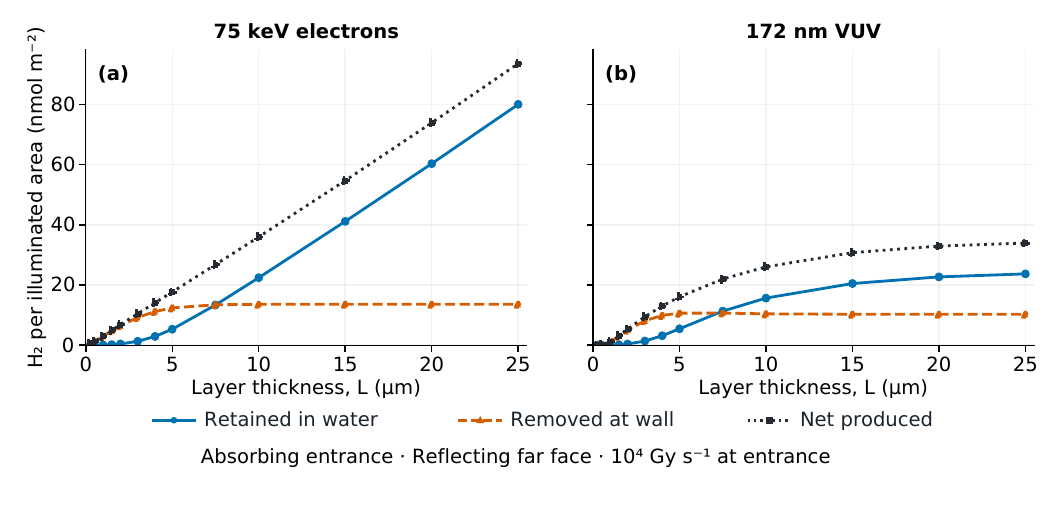}
\caption{Native MIRaCLE \Htwo{} inventories per illuminated area at 5\,ms as layer thickness is varied.}
\label{fig:mixed-boundary}
\end{figure}

We replace the irradiated face by an ideal absorbing (Dirichlet) boundary for all 13 mobile species, retaining reflection at the opposite face; solvent water is not absorbed. The reference solution is as described in Section~\ref{sec:homogeneous-dose-results}. Each thickness $L$ receives 75-keV electrons or 172-nm VUV at an entrance dose rate of $10^4$\,Gy\,s$^{-1}$. Figure~\ref{fig:mixed-boundary} compares the resulting inventories. These boundaries act on chemical transport, not on radiation. These idealised boundaries provide a comparison for thin water layers on plutonium oxide \citep{SimsOrr2024}. Since the absorbing boundary also removes \Hp{}, \OHm{} and other ions, the initially uniform acid--base concentrations are incompatible with their zero wall concentrations, and the model develops aqueous charge imbalance. It does not include self-consistent electric fields or ion migration. As shown in Figure~\ref{fig:mixed-boundary}, in thin layers, a near-quadratic dependence of mean retained \Htwo{} concentration on thickness can arise when production is balanced by diffusion to an absorbing boundary. The dependence on $L$ may help diagnose processes at immersed surfaces and will be examined further by Wilkins et al.\ \citep{WilkinsInPreparation}.

\subsection{Hydrogen Surface Models}
\label{sec:paper-surface}
We next introduce reactions at the irradiated face of a 5-$\mu$m layer. Reactive boundaries remain under development in MIRaCLE; the present reactive-layer approximation tests the sensitivity of bulk products to surface chemistry. Accordingly, we have used in-house codes that are not available in MIRaCLE at the present time.

Previous models treated thin irradiated water layers and compared VUV with ionising irradiation in water--oxide systems \citep{Bradshaw2023,ChristensenSunder1996,Klett2013VUV}. To our knowledge, this is the first matched comparison of the four proposed hydrogen-surface hypotheses under both electron and 172-nm VUV irradiation in one thin-layer model, using their coupled hydrogen and peroxide responses to test experimental discrimination.

\begin{figure}[!htbp]
\centering
\includegraphics[width=\linewidth,trim=4bp 0bp 18bp 0bp,clip]{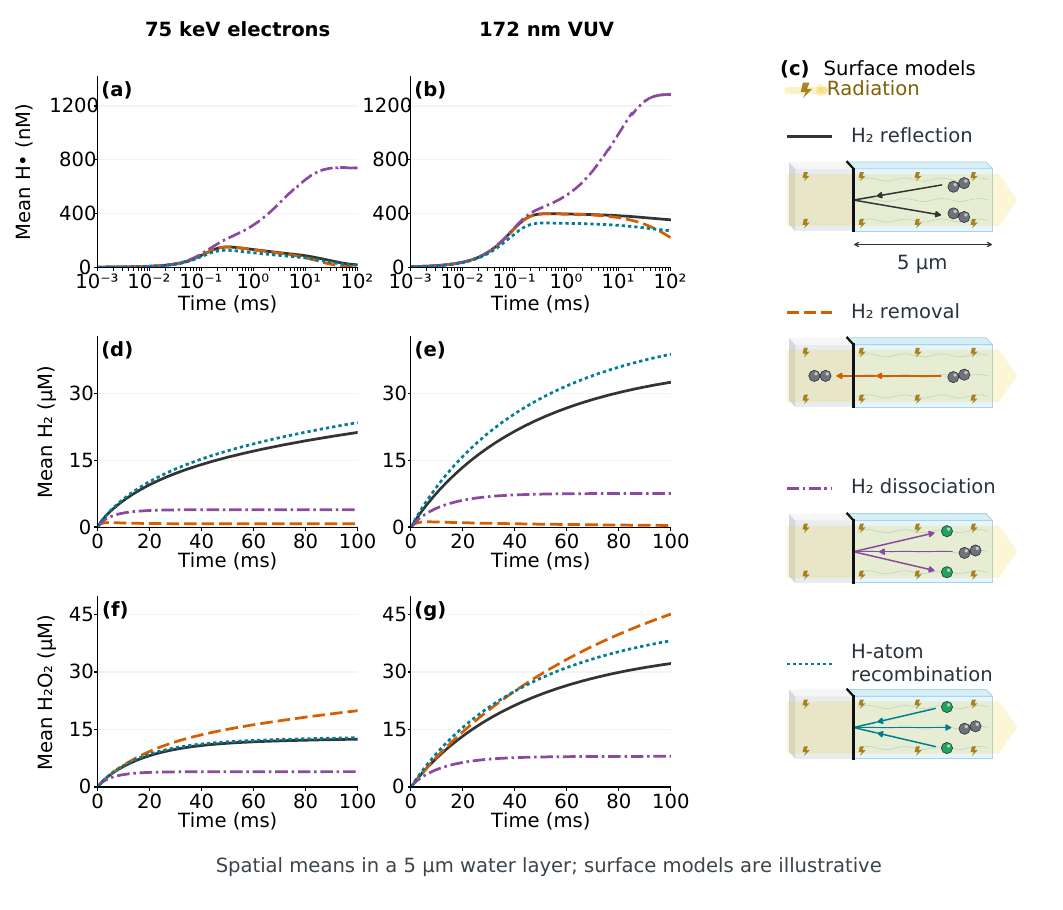}
\caption{Average concentrations of \Hd{} (a,b), \Htwo{} (d,e) and \HtwoOtwo{} (f,g) for the four surface hypotheses in (c), under 75-keV electrons (left) or 172-nm VUV (right). Conditions are defined in Section~\ref{sec:paper-surface}.}
\label{fig:paper-surface}
\end{figure}

Figure~\ref{fig:paper-surface} compares four models for the surface chemistry of \Hd{} and \Htwo{} with the surface placed at the irradiated face (depth 0\,$\mu$m). Both faces are otherwise reflecting for all mobile species. The models, illustrated in panel [c], represent contrasting fates of hydrogen at the interface. In the \Htwo{}-reflection model no surface reaction occurs. The \Htwo{}-removal model captures \Htwo{} at the surface without return, while the \Htwo{}-dissociation model returns two aqueous H atoms per captured \Htwo{}. The H-atom recombination model captures H atoms and returns \Htwo{} at half the capture rate. Surface H-atom recombination motivates the recombination model \citep{BeharRabani2006}, and alternative hydrogen fates are also relevant to water radiolysis on plutonium oxide \citep{SimsOrr2024}.

An immobile fictitious species $S$ ($D_S=0$) supplies the reactive layer, using MIRaCLE's existing reaction--diffusion machinery. Its Gaussian profile at the irradiated face has $\sigma=5$\,nm and one reactive site per nm$^2$; the rate coefficient gives an integrated capture strength of 500\,m\,s$^{-1}$, an illustrative strong-capture limit \citep{CollinsKimball1949}. This construction does not resolve real surface occupancy or material-specific kinetics. Irradiation lasts 100\,ms with an entrance dose rate of $10^4$\,Gy\,s$^{-1}$ for both sources. Table~\ref{tab:surface-means} gives the 100-ms concentrations. See Supplementary Section~\ref*{SI-sec:surface-impurities} for a comparison of the effects of initial dissolved oxygen and low levels of formate on these results.

\begin{table}[!htbp]\centering\caption{Average concentrations ($\mu$M) at 100 ms for the surface models in Figure~\ref{fig:paper-surface}.}\label{tab:surface-means}
\small
\setlength{\tabcolsep}{5pt}
\begin{tabular}{@{}llrrrr@{}}
\toprule
 & & \multicolumn{4}{c}{Surface model} \\
\cmidrule(lr){3-6}
Source & Species & Reflection & Removal & Dissociation & Recombination \\
\midrule
Electrons & \Hd{} & 0.0178 & 0.00386 & 0.740 & 0.0143 \\
 & \Htwo{} & 21.29 & 0.775 & 3.945 & 23.50 \\
 & \HtwoOtwo{} & 12.48 & 19.89 & 4.027 & 12.86 \\
\addlinespace
VUV & \Hd{} & 0.353 & 0.219 & 1.287 & 0.271 \\
 & \Htwo{} & 32.57 & 0.386 & 7.578 & 38.87 \\
 & \HtwoOtwo{} & 32.17 & 45.03 & 8.005 & 38.10 \\
\bottomrule
\end{tabular}\end{table}

\subsection{Nitrous oxide scavenging}
\label{sec:scavenger-surface}
\label{sec:proton-reduction-method}
\begin{figure}[!htbp]
\centering
\resizebox{\linewidth}{!}{%
  \includegraphics[trim=10bp 0bp 162.84bp 0bp,clip]{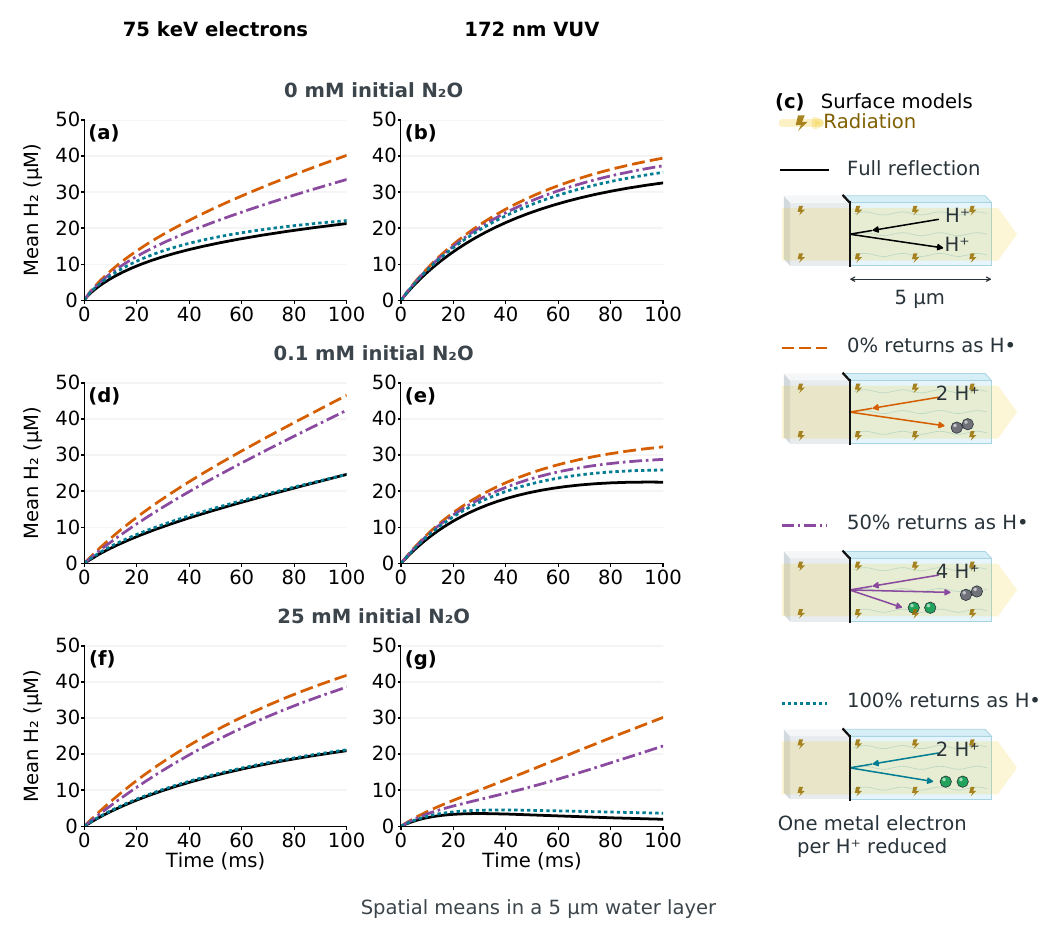}%
  \includegraphics[trim=368.2bp 0bp 10bp 0bp,clip]{figures/Figure_9_text.pdf}}
\caption{Layer-mean \Htwo{} for electron (left) and VUV (right) irradiation at initial \NtwoO{} of 0, 0.1 and 25\,mM (top to bottom). Panel (c) identifies the reflecting reference and three fates of reduced hydrogen.}
\label{fig:scavenger-inventory}
\end{figure}

The surface models in Figure~\ref{fig:paper-surface} prescribe the fate of \Hd{} or \Htwo{} when these species encounter the interface, with no charge flow through it. We extend this approach to hydrogen formed by interfacial charge transfer. Studies of hydrogen evolution on platinum support the formation of adsorbed hydrogen during reduction, followed by pathways that produce \Htwo{} \citep{Zhong2022PlatinumHydronium}. Pulse radiolysis of metal-coated \(\mathrm{TiO_2}\) suspensions also shows that interfacial reduction can generate \Htwo{} in irradiated aqueous systems \citep{BeharRabani2006}. We consider the release of reduced hydrogen into the water as free \Hd{} as a new model to define a range of interfacial behaviours. Table~\ref{tab:h2-model-separation} and Figure~\ref{fig:scavenger-inventory} compare the modelled \Htwo{} concentrations.

\begin{table}[!htbp]\centering
\caption{Average \Htwo{} at 100\,ms for Figure~\ref{fig:scavenger-inventory}. For reducing surfaces, percentages give the fraction of reduced hydrogen returned as aqueous H atoms.}
\label{tab:h2-model-separation}
\small
\setlength{\tabcolsep}{5pt}
\begin{tabular}{@{}lrrrrr@{}}
\toprule
 & & \multicolumn{4}{c}{Mean \Htwo{} ($\mu$M)} \\
\cmidrule(lr){3-6}
Source & Initial \NtwoO{} (mM) & Reflection & 0\% \Hd{} & 50\% \Hd{} & 100\% \Hd{} \\
\midrule
75-keV electrons & 0 & 21.29 & 40.20 & 33.51 & 22.12 \\
 & 0.1 & 24.65 & 46.57 & 42.42 & 24.62 \\
 & 25 & 20.94 & 41.85 & 38.57 & 21.20 \\
\addlinespace
172-nm VUV & 0 & 32.57 & 39.44 & 37.31 & 35.50 \\
 & 0.1 & 22.49 & 32.29 & 28.81 & 25.86 \\
 & 25 & 1.92 & 30.17 & 22.25 & 3.60 \\
\bottomrule
\end{tabular}
\end{table}

The effective reaction per captured proton is
\[
  \Hp{}+\mathrm{e}_{\mathrm{metal}}^-
     \longrightarrow f\,\mathrm{H}^{\bullet}_{\mathrm{aq}}
       +\frac{1-f}{2}\,\mathrm{H}_{2,\mathrm{aq}},
  \qquad f\in\{0,\tfrac12,1\}.
\]
Here \(f\) is the fraction of reduced hydrogen returned to the water as H atoms. The remaining hydrogen is returned as one \Htwo{} per two protons. The three model reducing surfaces share the same uptake rule for protons and the same reactions for hydrated electrons and other ions. Hydrated electrons reaching the reactive layer are removed, and anions are converted to their neutral counterparts, since the surface is treated as a conductor. Molecular \Otwo{} retains its EBmod reactions. We added a small aqueous oxygen extension for the neutral products of \Odm{} and \Othreedm{} uptake. Ground-state O reacts with \Otwo{} to form \ensuremath{\mathrm{O_3}} using an estimated aqueous rate coefficient. Ozone reacts with \eaq{}, \Otwodm{} and \Hd{}. We used the H-atom rate measured in acid solution as a provisional model \citep{Myers2025SolvatedO,Sehested1983Ozone}. The metal electron reservoir is implicit and there is no calculation of electrode potential, charge transport in the solid, or electromigration in the liquid. We retain the layer, solution and source profiles of Section~\ref{sec:paper-surface} and add 0, 0.1 or 25\,mM initially dissolved \NtwoO{}, whose concentration evolves. Electron capture and H-atom scavenging use \(\eaq+\NtwoO+\HtwoO{}\to\Ntwo{}+\OHd+\OHm{}\) and \(\Hd+\NtwoO\to\Ntwo{}+\OHd\), with rate coefficients \(8.7\times10^9\) and \(2.05\times10^5\)\,M$^{-1}$\,s$^{-1}$, respectively \citep{Anbar1973,Takahashi2004,Sargent2017,Kazmierczak2017}. The electron curves rise throughout the 100-ms irradiation at all three concentrations, as do the scavenger-free VUV curves.
\FloatBarrier
\section{Discussion}

\subsection{Hydrogen surface chemistry and product distributions}\label{sec:hydrogen-discussion}
The high H-atom inventory for \Htwo{} dissociation in Figure~\ref{fig:paper-surface} provides evidence for its return of H to solution. The larger direct H yield of the assumed VUV source also supplies more material for surface recombination: the recombination--reflection \Htwo{} difference at 100\,ms is 6.30\,$\mu$M for VUV and 2.21\,$\mu$M for electrons.

Relative to reflection, the model involving only \Htwo{} dissociation raises H and reduces peroxide in these calculations, while H-atom recombination increases peroxide. The changes reflect competition in the coupled network, particularly H-atom consumption of OH, which changes the OH available to form peroxide. The EBmod rate coefficients at 25\,$^\circ$C for $\Hd{}+\OHd{}\to\HtwoO{}$, $\Hd{}+\HtwoOtwo{}\to\OHd{}+\HtwoO{}$ and $\Hd{}+\HOtwod{}\to\HtwoOtwo{}$ are $1.09\times10^{10}$, $3.65\times10^7$ and $1.14\times10^{10}$\,M$^{-1}$\,s$^{-1}$, respectively. The last coefficient is also high, but the calculated \HOtwod{} concentration is much smaller than that of \OHd{}.

\begingroup
\widowpenalty=10000
By 100\,ms the entrance dose is 1000\,Gy and generated oxygen and products accumulate. Slow subsequent reactions of accumulated \Htwo{} and peroxide contribute to the longer response times. Peroxide can also react directly at other surfaces. A separate illustration of surface peroxide decomposition is shown in Supplementary Figure~\ref*{SI-fig:si_surface_peroxide}.
\par\endgroup

\subsection{Nitrous oxide as a perturbation of hydrogen surface chemistry}
Unlike the neutral-hydrogen surface processes of Figure~\ref{fig:paper-surface}, Figure~\ref{fig:scavenger-inventory} shows simulations concerning how reduced hydrogen enters the water. \NtwoO{} removes electrons and H atoms that could otherwise form aqueous \Htwo{}, whereas the molecular return channel supplies it directly. At 25\,mM \NtwoO{} under VUV, the reflection model and the model where all \Hp{} returns as \Hd{} show an early maximum and decline in the accumulation of \Htwo{}; the other models show continued accumulation beyond 100\,ms.

We selected the intermediate \NtwoO{} concentration because a concentration scan gives the largest absolute difference in the average \Htwo{} concentration at 100\,ms between full reflection and all-atom return under VUV. The maximum is broad. The sampled points from 0.05 to 0.20\,mM differ from the maximum separation of 3.36\,$\mu$M by less than 0.04\,$\mu$M (Supplementary Figure~\ref*{SI-fig:n2o-h2-separation}). At lower, nonzero \NtwoO{} concentrations, the order of these two models reverses under electron irradiation. For example, at 0.025\,mM the all-atom return model gives approximately 0.50\,$\mu$M less \Htwo{} than full reflection at 100\,ms. In scavenger-free water, it gives more. An immersed-surface experiment could compare \Htwo{} time courses with and without \NtwoO{} on the same surface. Some electrode materials can also reduce \NtwoO{} directly \citep{KudoMine1997NitrousOxide}. Matched dark and irradiated controls would help assess that reaction.

In developing this model, we assumed that \NtwoO{} does not partition to give an enhanced or depleted concentration near the immersed surface. The weak dependence of the model separation on dissolved \NtwoO{} near the intermediate concentration (Supplementary Figure~\ref*{SI-fig:n2o-h2-separation}) suggests that modest partitioning near that concentration would have little effect on the outcome.

The fate of reduced hydrogen at a metal--water interface is relevant to hydrogen evolution in water electrolysers. The scavenger comparison illustrates how dissolved \Htwo{} measurements could help distinguish direct release of \Htwo{} from its formation through reactions of H atoms in the water. The 172\,nm VUV source provides a controlled way to generate radicals directly in water. Earth's atmosphere absorbs solar radiation at this wavelength \citep{Allen2001TerrestrialUV}.

A related experiment could use a photoelectrode to study solar hydrogen production. In photoelectrochemical water splitting, a semiconductor absorbs sunlight and generates the charge carriers that drive hydrogen and oxygen evolution \citep{USDOE2026PEC}. Extending the modelling approach to such a system would require accounting for light absorption, charge transport and potential-dependent surface kinetics. These extensions could help identify which interfacial reactions to target when developing catalysts and photoelectrodes for more energy-efficient hydrogen production in the hydrogen economy.

\subsection{Inclusion of charge effects}
The calculations include charged aqueous species but omit self-consistent electric potentials and electromigration. Selective uptake or irradiation can produce charge separation, changing near-surface transport and chemistry \citep{ChanHalle1984ChargedInterfaces}. A future treatment should couple charge-conserving reaction and transport to appropriate electrical boundaries and counterions. Bradshaw's spectral Nernst--Planck treatment \citep{BradshawThesis2025} suggests a route, but is not used here.

\subsection{Feasibility of immersed-surface measurements}\label{sec:measurement-feasibility}
A $20\times40$\,mm$^2$ illuminated cell with the 5-$\mu$m layer of Figure~\ref{fig:paper-surface} contains 4\,$\mu$L of water. Unisense hydrogen microsensors have a specified detection limit of 0.3\,$\mu$M in water; a more sensitive option is specified below 50\,nM for tips of at least 50\,$\mu$m \citep{UnisenseHydrogenSensor}. An independent study reported a 0.22\,$\mu$M quantification limit for a 25-$\mu$m-tip sensor \citep{Sandfeld2024HydrogenMicrosensor}. Sensor dimensions exceed the modelled layer thickness, so an external measurement cell would be required. Mixing during transfer to this cell would remove the spatial concentration gradients, providing average concentrations directly comparable to those reported here. Dissolved-hydrogen gas chromatography has quantified 3\,nM in groundwater \citep{Dorgerloh2010Hydrogen}. Collecting 250 independent 4-$\mu$L runs would provide 1\,mL for external analysis. For \HtwoOtwo{}, an Amplex Red/horseradish peroxidase fluorescence assay has detected 50\,nM in a 100-$\mu$L reaction \citep{Zhou1997AmplexRed}. For this assay, sample dilution is used to bring the \HtwoOtwo{} concentration into a narrowly specified range. Mixing equal volumes of sample and assay reagent halves the predicted concentrations \citep{ThermoAmplexRedKit}. An ultra-micro fluorescence cuvette with a specified 70-$\mu$L filling volume could accommodate a 100-$\mu$L reaction \citep{Hellma2025Catalogue}, subject to compatibility, dilution range, calibration and validation; the required sample volume could be collected over repeated runs.

\subsection{From surface hypotheses to compatible kinetic models}
\label{sec:surface-inference}
The four models shown in Figure~\ref{fig:paper-surface}(c) are, of course, simplifications. In practice, combinations of these processes could occur at varying rates. A generalisation is to consider effective velocities $\boldsymbol v=(v_{\mathrm d},v_{\mathrm r},v_{\ell})$ for \Htwo{} dissociation, H-atom recombination and \Htwo{} loss, respectively. Velocity in this context takes the role of a rate constant, since the surface reaction rate (amount per area per time) is the effective velocity (length per time) multiplied by concentration (amount per volume). Each effective velocity is the integral of its pseudo-first-order capture coefficient through the reactive layer of Section~\ref{sec:paper-surface}; it is not a molecular speed or a probability per physical wall collision. In this representation, the pure reflection model is $(0,0,0)$\,m\,s$^{-1}$, while the other three models used above are $(500,0,0)$, $(0,500,0)$ and $(0,0,500)$\,m\,s$^{-1}$ for \Htwo{} dissociation, H-atom recombination and \Htwo{} loss, respectively.

\begin{figure}[!htb]
\centering
\includegraphics[width=.94\linewidth,height=.72\textheight,keepaspectratio]{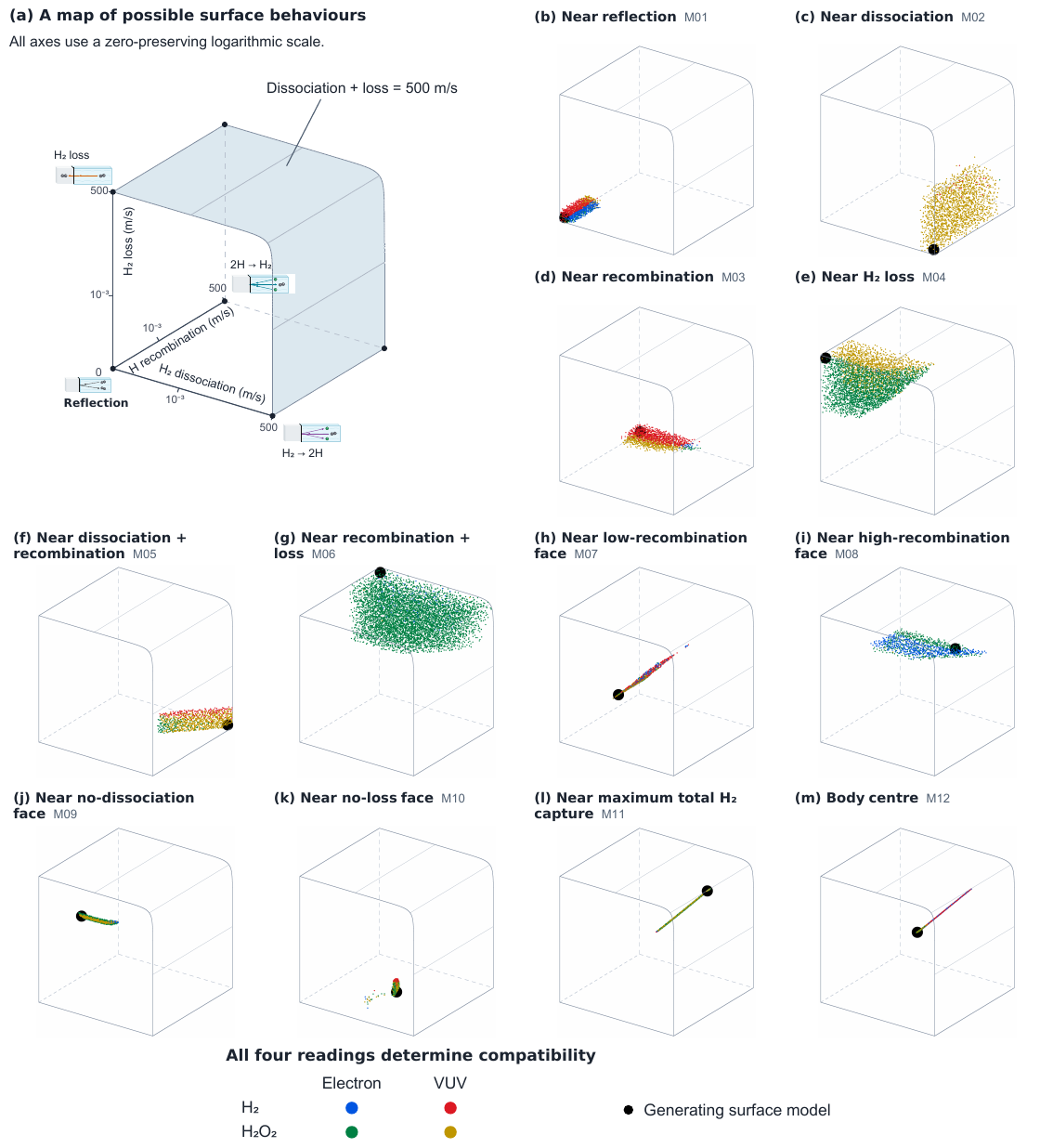}
\caption{\textbf{Which surface models could explain the same measurements?}
(a) Each position specifies three surface-reaction velocities. The murmuration plots (b–m) each show this full space. The black point marks the model used to simulate \Htwo{} and \HtwoOtwo{} concentrations at 100~ms for electron and VUV irradiation without added \NtwoO{}. Coloured points mark models compatible with all four readings ($D_{\mathrm{joint}}<1$ using the illustrative assay-error scales). Colour identifies the irradiation source with the larger combined discrepancy and, within that source, the product contributing more. In (m), faster \Htwo{} dissociation can accompany faster \Htwo{} loss while preserving agreement with all four readings.}
\label{fig:surface-compatibility}
\end{figure}

Dissociation and loss both consume \Htwo{}, so their effective velocities add to give the total \Htwo{} capture velocity. We therefore cap the sum of their velocities at 500\,m\,s$^{-1}$. Writing $\boldsymbol v=500(a,b,c)$\,m\,s$^{-1}$ then gives a triangle in the $(a,c)$ plane, with $a,c\geq0$ and $a+c\leq1$. Extending this triangle over $0\leq b\leq1$ gives a triangular prism. Its origin represents the surface where all species are reflected, and the other vertices represent the single processes in Figure~\ref{fig:paper-surface}(c) or recombination combined with either \Htwo{} channel. To display weak and strong capture together, we use the transformation for each axis
\begin{equation}
 u(v)=\frac{\ln(1+v/v_*)}{\ln(1+v_{\max}/v_*)},\qquad
 v_*=10^{-7}\,\mathrm{m\,s^{-1}},\quad v_{\max}=500\,\mathrm{m\,s^{-1}}.
\end{equation}
This transformation preserves zero and is applied to the prism boundary as well as its contents. The curved face in the plots of Figure~\ref{fig:surface-compatibility} is therefore the transformed straight constraint $v_{\mathrm d}+v_{\ell}=v_{\max}$.

Parameter-set interpretation and experiment planning build on established identifiability analysis \citep{Raue2009Identifiability}; stable-product inference of transient radiolysis chemistry also has precedents \citep{Joseph2008StableProducts}. We ask which velocity triplets are compatible with a set of measurements. Let $C_{e,p}(\boldsymbol v)$ be the predicted concentration and $y_{e,p}$ the measurement for condition $e$ (electron or VUV irradiation) and product $p$ (\Htwo{} or \HtwoOtwo{}). With predicted assay uncertainty $s_{e,p}$, we define
\begin{equation}
 r_{e,p}(\boldsymbol v)=\frac{C_{e,p}(\boldsymbol v)-y_{e,p}}{s_{e,p}},
 \qquad
 D_{\mathrm{joint}}(\boldsymbol v)=
 \left[\sum_{e=1}^{2}\sum_{p\in\{\mathrm{H_2},\mathrm{H_2O_2}\}}
 r_{e,p}(\boldsymbol v)^2\right]^{1/2},
\end{equation}
with $s_{e,\mathrm{H_2}}=0.3\,\mu\mathrm M$ and $s_{e,\mathrm{H_2O_2}}=(d_e/30)\,\mu\mathrm M$. Each term is a squared concentration residual normalised by a predicted assay uncertainty. The two irradiation sources give a total of four scalar readings for the two products.

In practical terms, a candidate model (i.e.\ a location in the transformed prism) is retained when its combined disagreement with the full set of readings is small compared with the assumed assay uncertainties: $D_{\mathrm{joint}}<1$. We call these \emph{murmuration plots} because the cloud of points, each representing a model that meets this rule, resembles a flock of starlings in flight. Several individually modest differences can add up to exclude a model. Colour identifies the largest contribution to the combined discrepancy. Supplementary Section~\ref*{SI-sec:surface-compatibility-guide} provides a less mathematical guide to this interpretation.

The hydrogen uncertainty uses the microsensor detection limit discussed in Section~\ref{sec:measurement-feasibility}. For peroxide, taking the 0.05-$\mu$M final-assay limit as three standard deviations and accounting for equal-volume reagent mixing gives $d_e/30$\,$\mu$M. The smallest predilution $d_e\in\{1,2,4,8,16\}$ that keeps the synthetic final-assay reading at or below 5\,$\mu$M is used and held fixed across candidate models, in keeping with how the assay would be performed.

The calculations retain the neutral-hydrogen channels, layer and source profiles of Figure~\ref{fig:paper-surface}. The twelve black model positions near the six vertices, five face centres and body centre of the transformed prism correspond to different model surfaces and are used to generate example measurements. Figure~\ref{fig:surface-compatibility} shows those measurements' associated feasibility clouds. Supplementary Video~S3 shows all twelve separately and together. The synthetic readings contain no added noise. The clouds use approximate interpolation supported by independent finite-volume calculations and are not calibrated confidence limits. Point density varies for visibility and carries no probability or volume weight. Dot colour identifies the experiment supplying the largest two-assay squared contribution to $D_{\mathrm{joint}}$ and the product supplying its larger term.

Clouds reflect unequal sensitivity to reaction strengths. Near the reflection condition, weak capture produces small observable changes. At sufficiently fast capture, supply through water and competing solution reactions limit the response, so further velocity increases have little effect. Diagonal clouds indicate compensating combinations. The molecular-hydrogen channels share a profile, with total capture $v_{\mathrm d}+v_{\ell}$ and H-return fraction $v_{\mathrm d}/(v_{\mathrm d}+v_{\ell})$. When capture is fast, increasing both velocities can preserve branching and product response, producing a diagonal direction in the coordinates used here. Dissociation and recombination can also recycle hydrogen, but their different reactants, diffusion and homogeneous reactions prevent general cancellation. Thin transverse widths indicate sensitive combinations; nonlinear chemistry, physical bounds and the coordinate transform bend, truncate or otherwise shape the clouds.

The colours in the feasibility clouds show how measurements complement one another. Hydrogen records product inventory; peroxide also responds to H-atom competition for OH. Electron and VUV sources populate the network differently. Peroxide often supplies the largest residual, but hydrogen and both sources dominate elsewhere. Dominance does not imply that other readings are redundant.

With characterised uncertainties and calibration of real experiments, this approach could guide experiment planning and interpretation. Before apparatus construction, simulations similar to those shown in Figure~\ref{fig:surface-compatibility} could be used to assess variations in design. Supplementary Section~\ref*{SI-sec:thin-layer-design} illustrates reducing the modelled water-layer thickness to 3\,$\mu$m and diluting all samples before analysis. For apparatus already constructed, MIRaCLE can be used to optimise the design of specific measurements by varying the total irradiation time, dose rate and choice of scavenger. This requires calibrated errors and correlations, detection and quantification limits, dilution and recovery, and uncertain dose, geometry and chemistry, including the model limitations noted in Section~\ref{sec:hydrogen-discussion}.
\par
\begin{figure}[!htb]
\centering
\includegraphics[width=\linewidth,trim=1bp 0bp 3bp 0bp,clip]{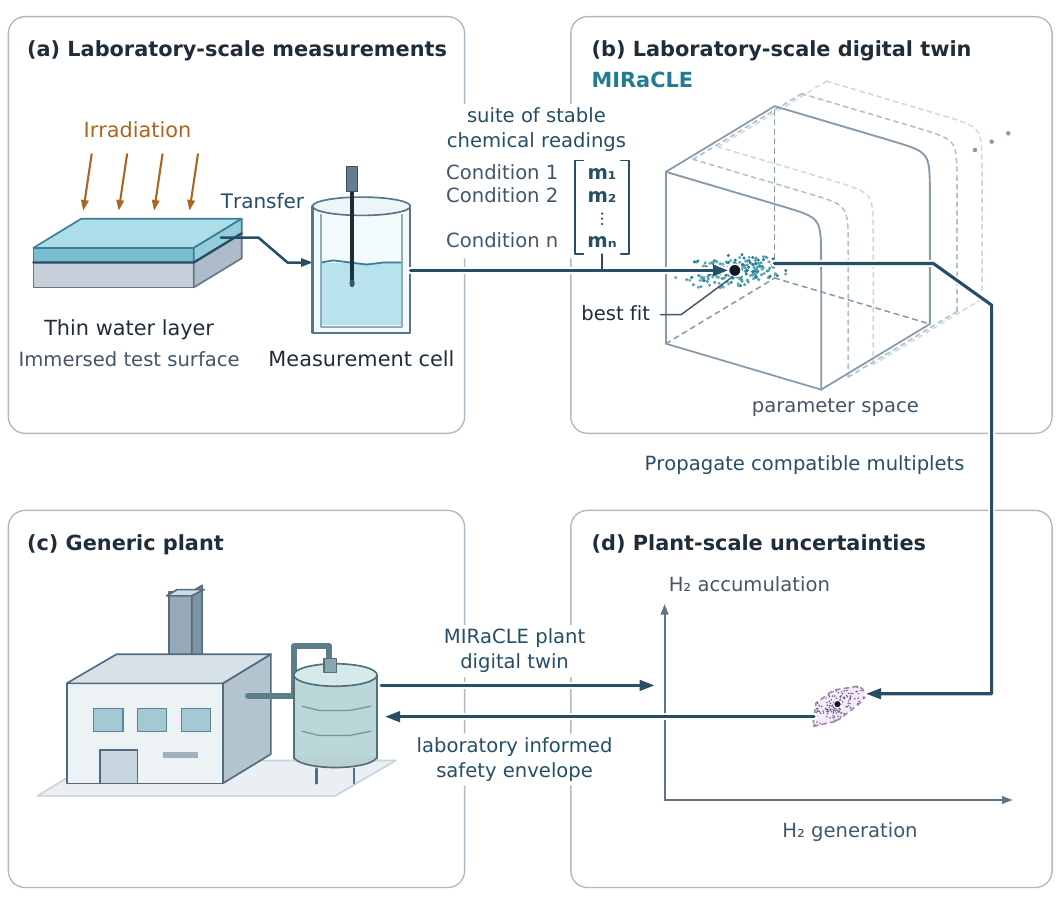}
\caption{\textbf{From laboratory measurements to a plant-scale safety envelope.}
(a) A thin water layer in contact with a test surface is irradiated in a series of experiments under different conditions. For each measurement condition, the sample is transferred and mixed before readings of stable chemical species are taken.
(b) The laboratory MIRaCLE twin uses the readings to constrain a multidimensional parameter space of unknown process rates or velocities. The transformed prism shows a three-dimensional view similar to those used in Figure~10. However, the offset outlines indicate that the full space can have many more than three dimensions in general. The black point marks the best fit, the single point that agrees most closely with the full suite of measurements across the various conditions. The surrounding cloud shows other compatible parameter multiplets.
(c) The spread in predictions can inform a safety envelope once the relevant uncertainties and operating conditions are characterised.
(d) Joint propagation of the compatible multiplets through a validated plant-scale digital twin gives the spread in predicted outputs. The black point marks the prediction from the laboratory best fit. The clouds and envelope are schematic.}
\label{fig:lab-to-plant}
\end{figure}

Figure~\ref{fig:lab-to-plant} outlines how the laboratory comparison could inform a plant-scale assessment. A suite of stable chemical readings, e.g.\ from irradiated thin-layer experiments, would constrain the unknown processes in a MIRaCLE laboratory-scale digital twin. The best fit is the parameter multiplet that minimises the combined discrepancy between the suite of measurements and the predictions of the laboratory-scale twin. Other multiplets could also feasibly have led to the observation, as was illustrated in Figure~\ref{fig:surface-compatibility}. In general, a multiplet in this parameter space may include unknown reaction rate constants as well as effective velocities, so a three-dimensional view displays only part of the joint parameter space. Furthermore, this paradigm is not limited to the thin-layer experiments simulated here.

MIRaCLE would also be used to build a plant-scale digital twin from the plant's geometry, materials, irradiation sources and operating conditions (Figure~\ref{fig:lab-to-plant}, panels c to d). Propagating the compatible multiplets jointly through this twin preserves compensating combinations and shows how the laboratory constraints affect predictions such as hydrogen generation and accumulation. A laboratory informed safety envelope would depend on applying those constraints to the relevant plant conditions, validating the plant model and accounting for the wider uncertainties.

Radiolysis modelling already informs plant safety assessments \citep{ONR2017Chemistry,Briggs2025RadiolysisValidation}. With a validated response model, correlated feasible velocity triplets could be propagated through a plant model to bound hydrogen production, accumulation or release. Keeping these triplets together preserves compensation effects, which would otherwise not feature in the plant model. For example, greater surface \Htwo{} dissociation releases H atoms, while greater H-atom recombination removes atoms and returns \Htwo{}. If the same pathways and transport regime control plant behaviour, that compensation may yield tight prediction bounds despite wide individual velocity ranges. This would generally lead to tighter and better quantified uncertainty envelopes and hence more robust safety cases informed by laboratory-scale measurements.

The approach can be extended to more dimensions by assigning an additional velocity to each further candidate surface process and applying the same measurement-based compatibility rule. A fuller suite of surface reactions could then be assessed together, retaining their correlated feasible combinations and using projections to display the resulting higher-dimensional clouds.

\FloatBarrier
\section{Conclusions}
MIRaCLE couples radiation chemistry to diffusion, geometry and user-defined sources. The examples show how dose rate, attenuation, selected surface reactions and solution composition affect molecular hydrogen and hydrogen peroxide distributions. The thin-layer calculations support a proposed experiment to test immersed-surface mechanisms. The compatibility maps show how joint hydrogen and peroxide measurements across electron and VUV irradiation could constrain the surface processes responsible. Furthermore, we have presented a vision of how MIRaCLE could support plant-scale safety cases informed by laboratory measurements through the development of laboratory- and plant-scale digital twins. Although further enhancements to the MIRaCLE codebase are envisaged, the examples presented here show its scope as a radiation-chemistry modelling tool. It is now at the point of supporting more widespread collaborative use; interested parties should contact the authors outlining their proposed use cases.
\FloatBarrier

\section*{Supplementary information}
The supplementary PDF is available under Ancillary Files on the arXiv abstract page. \VideoRecordNote{}

The Supplementary Materials contain the chemistry lists and extensions (Section~\ref*{SI-sec:chemistry}), irradiation sources (Section~\ref*{SI-sec:sources}), selected surface-model trajectories (Section~\ref*{SI-sec:surfaces}), scavenger and organic-impurity comparisons (Section~\ref*{SI-sec:impurities-scavengers}), the nitrous-oxide titration (Section~\ref*{SI-sec:n2o-titration}), and microbeam inputs (Section~\ref*{SI-sec:microbeams}). Supplementary Videos~S1 and S2 show the single- and three-beam alpha calculations from 0 to 1\,ms, including hydrated electrons (Section~\ref*{SI-sec:alpha-videos}). A less mathematical guide to the murmuration plots is given in Section~\ref*{SI-sec:surface-compatibility-guide}. Supplementary Video~S3 shows the rotating surface-velocity compatibility sets associated with Figure~\ref{fig:surface-compatibility} (Section~\ref*{SI-sec:surface-compatibility-video}). Supplementary Figures~\ref*{SI-fig:thin-layer-undiluted} and~\ref*{SI-fig:thin-layer-diluted} and Videos~S4 and S5 show the thin-layer compatibility sets for undiluted samples and for collection to 50\,$\mu$L, respectively (Section~\ref*{SI-sec:thin-layer-design}). The figures cover hydrated-electron source yields (Figure~\ref*{SI-fig:si-vuv-electron-yield-sensitivity}), surface peroxide decomposition (Figure~\ref*{SI-fig:si_surface_peroxide}), dissolved oxygen and formate (Figures~\ref*{SI-fig:surface-impurities} and~\ref*{SI-fig:oxygen-formate-combined}), and the nitrous-oxide scan (Figure~\ref*{SI-fig:n2o-h2-separation}). The tables list ToyRadiolysis species and reactions (Tables~\ref*{SI-tab:toy-species} and~\ref*{SI-tab:toy-reactions}), reference-core and optional EBmod reactions (Tables~\ref*{SI-tab:core} and~\ref*{SI-tab:extensions}), impurity comparisons (Table~\ref*{SI-tab:impurities}) and refined nitrous-oxide maxima (Table~\ref*{SI-tab:n2o-refined-maxima}). The following references are cited in the Supplementary Materials: \SupplementaryCitations

\section*{Author contributions}
Methodology, M.W. (MIRaCLE) and F.J.C. and M.W. (examples); software, M.W. (MIRaCLE) and F.J.C. and M.W. (examples); investigation, F.J.C.; writing---original draft preparation, F.J.C.; writing---review and editing, F.J.C. and M.W. Both authors have read and approved this manuscript.

\section*{Funding}
This research received no external funding and was supported entirely by internal University of Manchester resources.

\section*{Data availability}
The supplementary information gives the simulation inputs and selected results. Requests for the underlying simulation data may be directed to the corresponding author.

\section*{Acknowledgements}
We are grateful to Helen Steele and Steve Walters for their ongoing encouragement throughout the development of MIRaCLE. We thank Mike Jones and Ian Hinder for developing the MIRaCLE server system. We thank Georgia Bradshaw for developing a prototype code that helped the development of several ideas used in MIRaCLE. We also thank Jacob Anderson, Daniel Conn, Saoirse Currell, Zhanyue Leo Gao, Gus Taylor, Thomas Wilkins, Henry Labrow, Thomas Jervis and Charlie Perkins for contributing to the 2025 and 2026 MIRaCLE summer schools, and all attendees of the 2026 MIRaCLE showcase for useful feedback.

We used OpenAI Codex (variously 6.1 Terra, 6.2 Astra and 6.2 Sol) to adapt and run
example simulation scripts, check and export numerical results, and write and
revise programs for plots and schematics. We also used it to transcribe handwritten
manuscript edits into LaTeX. We reviewed the material included in the manuscript and take full responsibility
for its content.

\section*{Conflicts of interest}
The authors declare no conflicts of interest.

\begingroup
\small
\setlength{\bibsep}{3pt plus 1pt}

\endgroup
\end{document}